%% file: main.tex
\documentclass[11pt,a4paper]{article}
\usepackage[margin=26mm,top=24mm,bottom=26mm]{geometry}

\usepackage{amsmath,amssymb,amsthm,mathtools}
\usepackage{graphicx,booktabs,xcolor,tikz,enumitem}
\usepackage[round,authoryear]{natbib}

\usepackage{hyperref}
\theoremstyle{plain}
\newtheorem{theorem}{Theorem}
\newtheorem{lemma}[theorem]{Lemma}
\newtheorem{proposition}[theorem]{Proposition}
\newtheorem{corollary}[theorem]{Corollary}
\newcommand{\OPT}{\mathrm{OPT}}
\newcommand{\pos}[1]{[#1]_+}
\newcommand{\ind}[1]{\mathbf{1}_{\{#1\}}}
\newcommand{\eff}{U_{\mathrm{eff}}}
\newcommand{\eps}{\varepsilon}
\definecolor{ink}{HTML}{174965}
\definecolor{rust}{HTML}{A33B18}
\hypersetup{bookmarksdepth=2,colorlinks=true,linkcolor=ink,citecolor=ink,urlcolor=ink,
pdftitle={Tight Competitive Ratios for Non-Clairvoyant Online Scheduling with Long-Term Service Constraints},pdfauthor={Aleksandr E. Lyakh}}
\begin{document}
\begin{center}
{\LARGE\bfseries Tight Competitive Ratios for\\[3pt]
Non-Clairvoyant Online Scheduling\\[3pt]
with Long-Term Service Constraints\par}
\vspace{12pt}
{\large Aleksandr E. Lyakh\par}
\vspace{3pt}
Novosibirsk State University, Novosibirsk, Russia\\[1pt]
\href{mailto:a.lyakh@g.nsu.ru}{\texttt{a.lyakh@g.nsu.ru}}
\end{center}
\begin{abstract}
Starting two narrow jobs together can reduce queueing but may delay a wide job arriving one slot later. We quantify the cost of limiting such delays in online scheduling on five identical processors. Narrow jobs need two processors for either one slot or a fixed longer duration of two or three slots. Their durations are hidden at release. Wide jobs need three processors for one slot. Jobs run without preemption, and deterministic arrival constraints limit bursts. We minimize total flow time subject to a long-term bound on late starts of wide jobs. We determine the optimal deterministic competitive ratio as a function of the delay allowance. For a maximum job length of two slots, the ratio falls from $5/3$ to $3/2$ as the delay allowance increases from zero to $1/7$. For three slots, it falls from $7/4$ to $3/2$ at $1/5$. In both cases, the ratio stays at $3/2$ from that threshold up to, but excluding, an allowance of $1/2$. A scheduler that reserves credit before starting a potentially blocking pair attains the bound without additive cost. Matching lower bounds allow arbitrary memory and intentional idling. We give finite certificates for two amortized inequalities.

\end{abstract}

\section{Introduction}\label{sec:intro}

With five processors, two narrow jobs of width two can run together. A wide job of width three then has to wait for one of them to finish. Reserving three processors avoids this delay by making a narrow job wait. How much does that precaution cost in total flow time?

A narrow job ($A$) takes one or $P$ slots, where $P\in\{2,3\}$ is known but the individual length is hidden. A wide job ($B$) takes one slot. A token budget limits narrow releases and successive wide releases are at least $P$ slots apart. All jobs must finish without preemption.

Of the $N(T)$ wide jobs released before $T$, let $M(T)$ count those starting late. We require $M(T)\le\eps N(T)+o(T)$ on every infinite input. On finite inputs we compare total flow time with a clairvoyant optimum subject only to physical constraints (Section~\ref{sec:model}).

\begin{theorem}[Optimal trade-off]\label{th:main}
For $P\in\{2,3\}$ and $0\le\eps<1/2$, the best deterministic competitive ratio is
\begin{equation}\label{eq:main}
 \beta_P^*(\eps)=
 \max\left\{\frac32,\frac{2P+1+\eps}{(P+1)(1+\eps)}\right\}.
\end{equation}
An algorithm attains this ratio with no additive cost and guarantees $M(T)\le\eps N(T)+1$ at every horizon and $M(T)=0$ when $\eps=0$. The lower bound allows unbounded memory, intentional idling and any fixed additive constant.
\end{theorem}

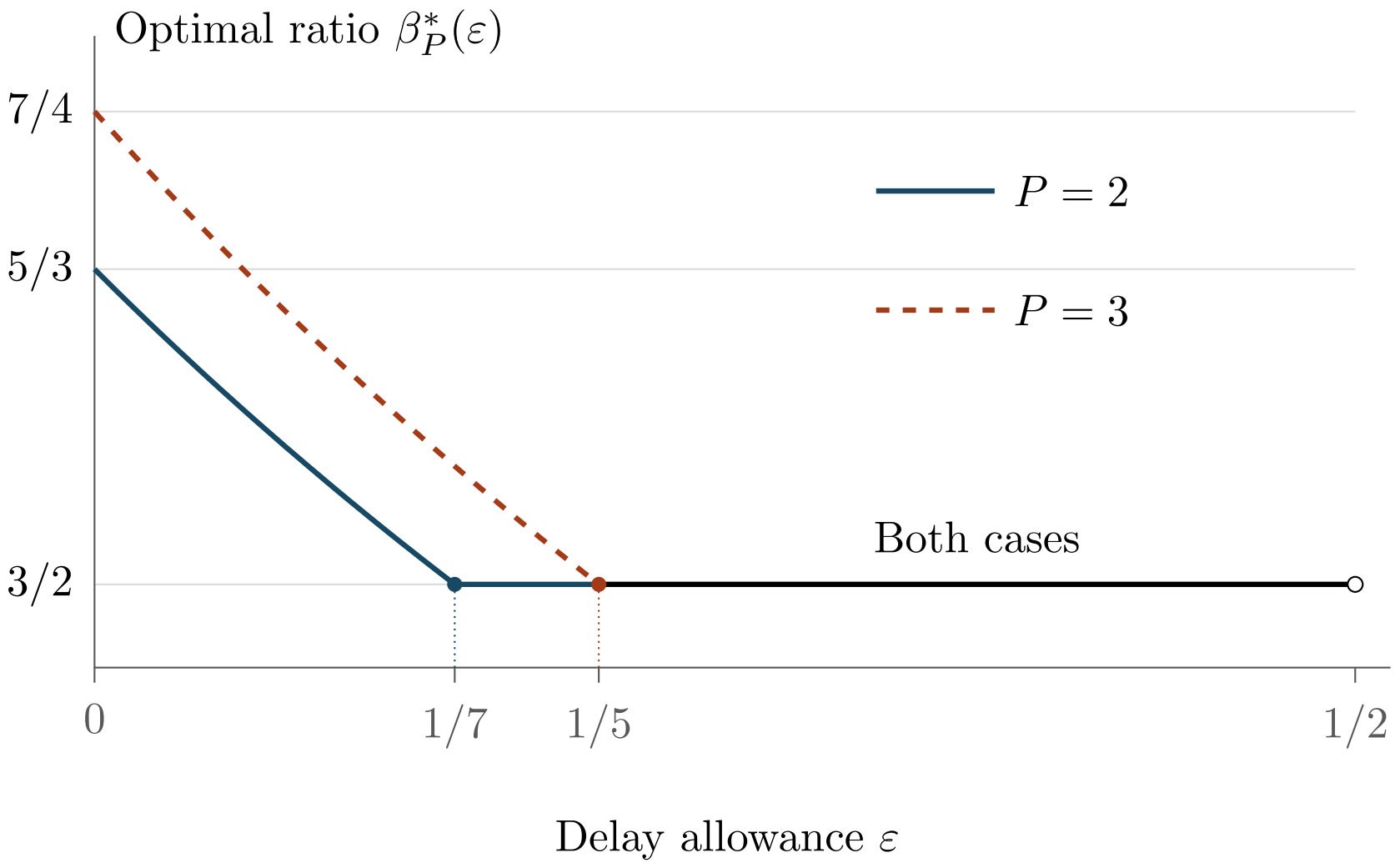
\begin{figure}[htbp]
\centering
\begin{tikzpicture}[x=20.0cm,y=15.0cm,font=\small]
\foreach \y/\lab in {1.5/{3/2},1.666667/{5/3},1.75/{7/4}}{
 \draw[black!14] (0,\y)--(.50,\y);
 \node[left=1pt] at (0,\y){$\lab$};}
\draw[black!65,thin] (0,1.79)--(0,1.456)--(.514,1.456);
\foreach \x/\lab in {0/0,.142857/{1/7},.20/{1/5},.5/{1/2}}{
 \draw[black!65] (\x,1.456)--(\x,1.448) node[below=1pt]{$\lab$};}
\draw[densely dotted,ink] (.142857,1.456)--(.142857,1.5);
\draw[densely dotted,rust] (.2,1.456)--(.2,1.5);
\draw[ink,very thick,domain=0:0.142857,samples=35] plot(\x,{(5+\x)/(3*(1+\x))});
\draw[ink,very thick] (.142857,1.5)--(.2,1.5);
\draw[rust,very thick,dashed,domain=0:0.2,samples=35] plot(\x,{(7+\x)/(4*(1+\x))});
\draw[black,very thick] (.2,1.5)--(.5,1.5);
\fill[ink] (.142857,1.5) circle (1.7pt);
\fill[rust] (.2,1.5) circle (1.7pt);
\draw[fill=white] (.5,1.5) circle (1.7pt);
\node at (.251,1.365) {Delay allowance $\eps$};
\node[anchor=west] at (.001,1.792) {Optimal ratio $\beta_P^*(\eps)$};
\draw[ink,very thick] (.31,1.708)--(.357,1.708) node[right,black] {$P=2$};
\draw[rust,very thick,dashed] (.31,1.645)--(.357,1.645) node[right,black] {$P=3$};
\node[above] at (.35,1.508) {Both cases};
\end{tikzpicture}
\caption{The exact ratios in Theorem~\ref{th:main}. The solid dots mark the two thresholds. The open circle excludes $\eps=1/2$}\label{fig:frontier}
\end{figure}

Figure~\ref{fig:frontier} shows the threshold $\tau_P=\frac{P-1}{3P+1}$. Below this threshold a sequence of long jobs forces a choice between queueing and using the allowance. Above it the hidden durations alone sustain a ratio of $3/2$ under the service requirement. The algorithm therefore has no reason to spend the entire allowance.

The upper bound uses a reserve for one potential delay. A pair of narrow jobs can block at most one wide arrival. This lets the scheduler authorize the pair before its durations are known and recover the reserve if the risk passes. Two amortized inequalities quantify the benefit and cost of these decisions. Their intersection gives the decreasing branch of~\eqref{eq:main}. The lower bound uses a single infinite input for each construction, so the time normalization remains meaningful even against a scheduler that deliberately waits.

\section{Related work}
\label{sec:related}

\paragraph{Online scheduling of rigid jobs}
The time at which a scheduler commits to a job matters even on a small
number of processors. In the online list model, the scheduler must place
each job before seeing the next one. For jobs requiring one processor each,
\citet{braun25} construct adversarial lists that give a lower bound on
the competitive ratio for makespan on four identical processors.
For rigid parallel jobs, each job specifies how many processors it must
occupy simultaneously. \citet{hurink08,hurink11} establish the optimal
competitive ratio of $2$ for makespan on two machines and give algorithms
for larger machine pools. In the present model, jobs arrive over time. The scheduler
can defer a start until it sees further arrivals, but every slot of
deferral contributes to total flow time.

\citet{vaze24} studies competitive flow time minimization for jobs that
require simultaneous service from several servers. The scheduler learns
both the processing time and the server requirement at release and may
preempt and migrate jobs. Even for unit processing times, the worst-case
ratio grows at least linearly with the number of servers in that model.
Here the pool has fixed size, the arrival process obeys deterministic
restrictions, and a start commits the required processors for the entire
processing time. Starting a second narrow job can therefore prevent a
wide job from starting at its next possible release.

\paragraph{Processing time information and flow time}
With preemption and known processing times, \citet{leonardi07} analyze
shortest remaining processing time on parallel machines.
For nonpreemptive online scheduling of jobs that each require one machine,
Geng et~al.\ (2026, preprint \href{https://arxiv.org/abs/2511.03485v3}{arXiv:2511.03485v3})
derive bounds in terms of the numbers of jobs and machines
and study how the bounds change when the scheduler can discard work and
restart a job. Our scheduler has no such option.

Nonclairvoyant scheduling compares decisions made without advance
knowledge of job lengths with a clairvoyant optimum \citep{motwani94}.
\citet{becchetti04} analyze randomized multilevel feedback for total
flow time on single and parallel machines. In a model with gradual
disclosure, \citet{lindermayr26} allow a job on a single machine to be
preempted as the lengths of successive operations become known.
Here one slot of processing reveals a narrow job's length. If the job
continues, the scheduler can use that information to plan other starts
but must let the running job finish.
Another way to accommodate unknown lengths is to adjust processing rates
within a packing polytope \citep{im18}. \citet{jaeger26} sharpen the
competitive guarantees for proportional fairness in this model for
total weighted completion time. A rigid job in our model leaves no
freedom to adjust its rate after it starts.

\paragraph{Service trade-offs in multiserver queues}
\citet{grosof22} analyze mean response time in heavy traffic under
Poisson arrivals and preemptive service. For nonpreemptive service,
\citet{chen26} periodically change which jobs take priority to reduce
variability in waiting times. \citet{wang26} characterize the trade-off
between large-job mean response time and small-job throughput when
large jobs need every server and small jobs are always available.
Here a narrow and a wide job fit together. A delayed wide job counts
once toward the service constraint regardless of how long it waits,
while its entire wait contributes to flow time.

\paragraph{Arrival restrictions and long-term constraints}
\citet{chatterjee18} use graph games to analyze competitive performance
under restrictions on release sequences, with utility earned by meeting
firm deadlines. Our release restrictions likewise limit the adversary.
A separate constraint governs the scheduler's decisions. In the
language of approachability \citep{blackwell56}, the target set is the
nonpositive half-line. The quantity that must approach this set is the
number of delayed wide jobs minus the allowance, divided by elapsed time.
In online convex optimization, \citet{mahdavi12} bound both regret and
cumulative constraint violation. \citet{yu20} use virtual queues to
obtain a constant violation bound under a strict feasibility assumption.
We compare total flow time with the minimum achievable by an offline
schedule subject only to the hard constraints.
The question is how much the optimal competitive ratio can improve as the
allowance for delayed starts increases.

\section{Model and scope}\label{sec:model}

\subsection{Resources and information}
Time is slotted. At each integer $t\ge0$, completions are processed first, then releases, then starts. Job $j$ has a distinct identifier from a totally ordered set, a release time $r_j$, a processing time $p_j$ and a width $h_j$. Its width is the number of processors it requires simultaneously. The two classes have
\[
  (h_j,p_j)\in\begin{cases}\{(2,1),(2,P)\} & \text{for class } A,\\
  \{(3,1)\} & \text{for class } B.\end{cases}
\]
Every job must start exactly once at a finite integer $s_j\ge r_j$, even on an infinite input. It runs without interruption until $C_j=s_j+p_j$. Feasibility requires
\begin{equation}\label{eq:capacity}
  \sum_{j:\,s_j\le t<C_j}h_j\le5\qquad(t\ge0).
\end{equation}
The algorithm knows $P$, $\eps$, all released identifiers, classes, release times, its own decisions and observed completions. It cannot observe the end of the input. The adversary fixes $p_j$ at release. A narrow job still running one slot after its start must have length $P$. Waiting reveals no information about its length. Deterministic algorithms take identical actions on identical observable histories. Future arrivals may depend on past actions.

\subsection{Admissible arrivals}
Write $k_t$ for the number of new narrow jobs and $x_t$ for the available tokens just before their release. We require
\begin{equation}\label{eq:tokens}
\begin{aligned}
 x_0&=2P,\quad Pk_t\le x_t,\\
 x_{t+1}&=\min\{2P,x_t-Pk_t+1\}.
\end{aligned}
\end{equation}
Every narrow job uses $P$ tokens, including a job that finishes in one slot. The source replenishes one token per slot, even during idle periods. Wide jobs use no tokens. Their successive release times differ by at least $P$.

These assumptions admit bursts of two narrow jobs. Over any $H\ge1$ consecutive slots, the number of narrow arrivals is at most $2+\lfloor(H-1)/P\rfloor$. In particular, three narrow jobs cannot arrive in a window of $P$ slots. The spacing of wide arrivals limits a blocking episode of length at most $P$ to one new wide job. Both restrictions enter the proof. No arrival distribution is assumed.

\subsection{Two performance requirements}
For a finite input $I$ define
\begin{equation}\label{eq:objective}
 J(I)=\sum_{j\in I}(C_j-r_j)
      =\sum_{j\in I}p_j+\sum_{j\in I}(s_j-r_j).
\end{equation}
This includes work completed after the last release. Let $\OPT(I)$ minimize~\eqref{eq:objective} under the physical constraints with full input knowledge. The benchmark has no service constraint. The online algorithm must satisfy $J(I)\le\beta\OPT(I)+B_0$ for every finite admissible input with a common constant $B_0\ge0$.

For any real $T>0$, $N(T)$ counts wide jobs with $r_j<T$ and $M(T)$ counts the subset with $s_j>r_j$. Writing $\pos{y}=\max\{y,0\}$, we require on each infinite admissible input
\begin{equation}\label{eq:service}
 \lim_{T\to\infty}\frac{\pos{M(T)-\eps N(T)}}{T}=0.
\end{equation}
We take $\beta_P^*(\eps)$ to be the infimum of competitive ratios over all deterministic algorithms meeting these requirements.

A late job contributes one event to $M$, irrespective of its waiting time. For instance, if wide arrivals occur only at times $P,4P,9P,\ldots$, then $N(T)=O(\sqrt{T})$. Even delaying all of them would satisfy~\eqref{eq:service} at $\eps=0$. The upper bounds below control each prefix. The lower bounds need only~\eqref{eq:service}.

\subsection{Why five processors?}\label{sec:width}
The capacity permits two narrow jobs or one job of each class, but excludes two wide jobs and any triple. Five is the smallest such capacity for distinct positive integer widths. Indeed, $u<v$ and $u+v\le m<3u$ imply $u\ge2$ and $m\ge5$.

\begin{corollary}[Equivalent capacities]\label{cor:widths}
Theorem~\ref{th:main} also applies with $m$ processors and fixed integer widths $u<v$ whenever
\[
 u+v\le m<\min\{3u,2v\}.
\]
In particular, one may take $m=2u+1$ and $v=u+1$ for any integer $u\ge2$.
\end{corollary}
\begin{proof}
The same multisets of classes fit in a slot. Relabelling widths therefore preserves every feasible start sequence, the observed history up to this relabelling, and both performance measures. Simulation in either direction preserves the offline optimum and the attainable ratios.
\end{proof}

A pool of identical GPUs is one example of this packing constraint. The arrival envelope and the two possible long durations are modelling assumptions. At $P=2$ a blocking pair can delay a wide job by one slot. At $P=3$ it can also delay it by two slots. This difference changes the lower bound on offline flow time and the certificate in Section~\ref{sec:balances}. The finite verification here covers these two durations only.

\section{Two scheduling policies}\label{sec:policies}

\subsection{When can the second job start?}

At time $t$ let $n$ denote the number of running narrow jobs and $a$ the age of the earliest start among them, with $a=0$ if $n=0$. Recompute both after each start. Let $\bar b$ be the time since the most recent wide release, capped at $P$ and set to $P$ if none has occurred. After processing the current arrivals, the next possible wide release is at least $g=\max\{1,P-\bar b\}$ slots away.

When one narrow job runs, a second waits and no wide job is present, a sufficient test for starting the second safely is
\begin{equation}\label{eq:safe}
 P-a\le g.
\end{equation}
The running job will finish by $t+P-a$. A wide arrival at that very instant sees the freed processors.

Let $\sigma$ be any deterministic choice among waiting narrow jobs based on the observed history. For the \emph{safe policy} $S_P$, give priority to jobs that have waited at least $P-1$ slots, in order of earliest release and then smallest identifier. Otherwise use $\sigma$. At each slot, process completions and arrivals, start a waiting wide job if $n\le1$, and start a narrow job if $n=0$ and one waits. If one narrow job runs, another waits and no wide job is present, start the second if and only if~\eqref{eq:safe} holds. Run the selected jobs for one slot. The policy never blocks a wide arrival.

\subsection{Reserving credit for a possible delay}

For $0<\eps<1/2$ define
\begin{equation}\label{eq:c}
 c_*=\frac{2(P+1)}{P-1},\qquad
 c=\max\left\{c_*,\frac{1-\eps}{\eps}\right\}.
\end{equation}
The \emph{credit policy} $C_P(c)$ uses $\sigma$ without a waiting-time priority. Its available credit $z$ and reservation flag $q$ start at $(z,q)=(c+1,0)$. A reservation moves $c$ units from $z$ into a separate account. A delayed wide arrival consumes that reservation. If the risk disappears first, the scheduler recovers the credit. Credit is independent of the arrival tokens in~\eqref{eq:tokens}.

\begin{figure}[htbp]
\hrule\smallskip
\noindent\textbf{Policy $C_P(c)$ in one slot}\par
\smallskip
\begin{enumerate}[label=\arabic*.,leftmargin=1.5em,itemsep=.35em,topsep=0pt]
\item Record completions, then add all arrivals to the queues. Update $n,a,\bar b,g$.
\item If $q=1$, apply the first matching rule.
\begin{itemize}[leftmargin=1.2em,itemsep=.12em,topsep=.15em]
\item A new $B$ finds $n=2$. Set $q\gets0$ and leave $z$ unchanged.
\item Otherwise, if $n\le1$ or $P-a\le g$, set $(z,q)\gets(\min\{c+1,z+c\},0)$.
\item Otherwise keep the reservation.
\end{itemize}
\item If a $B$ waits and $n\le1$, start it. Only if it arrived now set $z\gets\min\{c+1,z+1\}$.
\item If $n=0$ and an $A$ waits, start one using $\sigma$.
\item If $n=1$, an $A$ waits and no $B$ is waiting or running, use the following order.
\begin{itemize}[leftmargin=1.2em,itemsep=.12em,topsep=.15em]
\item If $P-a\le g$, start the second $A$.
\item Otherwise, if $a=0$ and $z\ge c$, set $(z,q)\gets(z-c,1)$ and start the second $A$.
\item Otherwise leave it waiting.
\end{itemize}
\item Execute one slot without preemption.
\end{enumerate}
\smallskip\hrule
\caption{The credit policy. Testing for a blocked arrival before returning the reserve is essential. A new wide job resets the spacing clock}\label{fig:policy}
\end{figure}

Figure~\ref{fig:policy} specifies the order of operations. The restriction $a=0$ permits a risky start only when both narrow jobs start together. For example, take $P=2$, $\eps=1/5$ and hence $c=6$. Release two long narrow jobs at time zero and a wide job at time one. The safe policy starts the narrow jobs at times zero and two. The credit policy starts both at zero and the wide job at two. Table~\ref{tab:example} shows why counting late starts separately from flow time matters.

\begin{table}[htbp]
\caption{One input under both policies. Each pair of times gives the starts of the two narrow jobs.}\label{tab:example}
\centering
\setlength{\tabcolsep}{9pt}\begin{tabular}{@{}lcccc@{}}
\toprule
Policy & $A$ starts & $B$ start & Late starts & Flow time\\
\midrule
$S_2$ & $0,2$ & 1 & 0 & $2+4+1=7$\\
$C_2(6)$ & $0,0$ & 2 & 1 & $2+2+2=6$\\
\bottomrule
\end{tabular}
\end{table}

\subsection{Feasibility and the service bound}\label{sec:feasibility}

\begin{lemma}[Queue size]\label{lem:queue}
Under either policy, there are at most two unfinished narrow jobs after arrivals and at most one waiting narrow job before arrivals.
\end{lemma}
\begin{proof}
Before arrivals let $Y$ assign $P$ to each waiting narrow job and $P-a_j$ to each running one of age $a_j$. Then $Y+x_t\le2P$. A release transfers $P$ from $x_t$ to $Y$ and a start preserves $Y$. Whenever a narrow job is present the policy runs at least one, reducing $Y$ by at least one over the slot, while the source gains at most one token. Otherwise $Y$ is zero at the next boundary.

To see why a third job cannot arrive, write $x^+=x_t-Pk_t$. If one job runs and another waits before arrivals, then $x_t\le a<P$, so no new narrow job can arrive. When the second job starts, $x^+\le a<P$, where $a$ is the age of the older job. Until one finishes, the token count grows no faster than that age and remains below $P$. With a single old narrow job before arrivals, $x_t<2P$ permits at most one new job. From an empty system at most two arrive. These cases prove the claim by induction since at least one of any two runs.
\end{proof}

A wide job blocked on release finds two narrow jobs that started earlier. One finishes within $P-1$ slots, so the wide job starts and completes by the next possible wide release. A safe second start cannot cause a delay. A risky pair can delay at most one wide job, and until the risk passes its reservation remains open. This also proves that the capacity test in each policy suffices.

\begin{lemma}[Credit balance]\label{lem:service}
For $C_P(c)$ and every $T>0$,
\begin{equation}\label{eq:prefix}
 M(T)\le \frac{N(T)}{c+1}+1\le\eps N(T)+1.
\end{equation}
\end{lemma}
\begin{proof}
Put $K=z+cq$. During a reservation $z\le1$, since opening it leaves at most one unit and any new wide job resolves the risk before crediting its start. Thus returning a reservation loses no credit. Let $\eff$ be the sum of increments actually credited to $z$ for immediate wide starts in the prefix. Each late start consumes one reservation and no other action consumes credit. Hence
\begin{equation}\label{eq:stock}
 K=c+1+\eff-cM,\qquad 0\le\eff\le N-M.
\end{equation}
Here $M,N$ count the releases before $T$. Since $K\ge0$, rearrangement gives~\eqref{eq:prefix}. The argument counts integer release slots and therefore covers real horizons.
\end{proof}

\begin{lemma}[Individual completion]\label{lem:completion}
Every released job completes in finite time under either policy, for every allowed selector $\sigma$.
\end{lemma}
\begin{proof}
Only narrow jobs remain to be considered. Under $S_P$, a job still waiting after $P-1$ slots has priority over all new releases by Lemma~\ref{lem:queue}. It waits at most a further $P$ slots for the other running job.

Suppose a fixed narrow job waits forever under $C_P(c)$. From its release on, exactly one other narrow job runs in every slot by Lemma~\ref{lem:queue}. No second start occurs and, after any old reservation is cleared, no new one opens. All subsequent wide arrivals start immediately. Infinitely many of the other narrow jobs must be long, since a tail of unit jobs would require one narrow arrival per slot on average, contradicting~\eqref{eq:tokens}.

Consider a long job starting at $s$ on this tail. In slot $s+P-1$ the waiting job would start by~\eqref{eq:safe} unless a wide job occupied the remaining processors. Thus there are infinitely many immediate wide starts. Credit eventually reaches $c$ and stays at least $c$. For any long start after that time, a wide job must also be present at $s$, since otherwise the policy starts the waiting job with a reservation. The two wide releases at $s$ and $s+P-1$ violate their minimum spacing.
\end{proof}

\section{Upper bounds on total flow time}\label{sec:balances}

Fix a finite input and run the policy until all jobs finish. If a reservation remains open after the last completion, run one additional slot without arrivals. This closes the reservation without changing any of the sums below. In slot $t$ let $L_t$ count all unfinished jobs after releases and $R_t$ count the jobs running after dispatch. The total processing time $W$ and total flow time satisfy
\[
  W=\sum_jp_j=\sum_t R_t,\qquad J=\sum_t L_t .
\]
Each job contributes one unit per slot, regardless of width.

\subsection{The safe policy}

\begin{proposition}\label{prop:safe}
The safe policy satisfies $J\le(2P+1)\OPT/(P+1)$.
\end{proposition}
\begin{proof}
Before arrivals let $q_A$ indicate a waiting narrow job, and let $r_A$ count running narrow jobs. Write $x=x_t$ and set
\[
 V=q_A x-P\ind{q_A=1,\,r_A=0,\,x=P}.
\]
The bounds in Lemma~\ref{lem:queue} give $0\le V\le P-1$. We claim that in each slot
\begin{equation}\label{eq:safedrift}
 (P+1)L_t-(2P+1)R_t\le V'-V,
\end{equation}
where the prime denotes the next boundary before arrivals.

With no waiting job the left side is $-PR_t$, which suffices since an empty slot has $V=V'=0$. If one narrow job waits, exactly one narrow job runs. With a wide job running as well the left side is $1-P$. It remains to cover a slot with two narrow jobs, only one running, and no wide job. The left side is then one.

The second start failed~\eqref{eq:safe}, so the running job has age $a\le P-2$. Therefore $x^+\le a$ and $1\le x'=x^++1\le P-1$. The waiting job remains queued at the next boundary, so $V'=x'$ even if the running job completes. If no narrow job arrived, $V=x$. If one or more arrived, $V=0$ since a pre-existing waiter could admit a new arrival only with $x=P$ and no running narrow job. In both cases $V'\ge V+1$. Summing~\eqref{eq:safedrift} proves the assertion since both endpoint potentials vanish and $W\le\OPT$.
\end{proof}

\subsection{Unavoidable waiting in the offline schedule}

The processing bound $W$ ignores congestion that even a clairvoyant scheduler must incur. For each job draw its nominal interval $[r_j,r_j+p_j)$, as if it started on arrival. If a wide job arrives at $t$ inside the nominal intervals of two narrow jobs $i,j$, define the conflict weight
\begin{equation}\label{eq:h}
 h_t=\min\left\{
 \begin{aligned}
 &\min(r_i+p_i,r_j+p_j)-t,\\[-2pt]
 &t-\max(r_i,r_j)+1
 \end{aligned}
 \right\}.
\end{equation}
Set $h_t=0$ otherwise. The first term is the least remaining nominal processing time. The second is the smallest delay that could move one narrow start past $t$.

\begin{lemma}\label{lem:offline}
For every finite input, $S=W+\sum_t h_t\le\OPT$.
\end{lemma}
\begin{proof}
Suppose the total wait of the three jobs at a conflict were less than $h_t$. The second term in~\eqref{eq:h} and integrality imply that both narrow jobs start by $t$. The first term implies that neither can have finished when the wide job starts, since delaying a narrow job only moves its completion later. The three jobs would then require seven processors.

By~\eqref{eq:tokens}, at most two narrow nominal intervals cover any slot. A narrow nominal interval contains at most one wide release by the spacing constraint. Thus distinct conflicts involve disjoint jobs and their waiting costs add.
\end{proof}

For $P=2$ every conflict has weight one. For $P=3$ a conflict has weight two precisely when both narrow jobs have length three and arrived one slot before the wide job. Counting only the number of conflicts would lose a unit of unavoidable waiting in this case.

\subsection{Two inequalities for the credit policy}

Let $m_t$ indicate a new wide job that starts late and let $e_t$ be the increment actually credited for an immediate wide start. In particular $0\le e_t\le1$ and a previously delayed job earns no credit when it finally starts. Over the complete execution write $M=\sum_t m_t$ and $\eff=\sum_t e_t$.

\begin{lemma}[Amortized bounds]\label{lem:ledgers}
For $P\in\{2,3\}$ and all real $c\ge c_*$, the credit policy satisfies both
\begin{align}
 (P+1)J+2P(P+1)M &\le(2P+1)S,\label{eq:first}\\
 2J+2(P+1)M &\le3S+(P-1)\eff.\label{eq:second}
\end{align}
\end{lemma}
\begin{proof}
For each slot set $H_t=R_t+h_t$. We give a finite certificate for the following inequalities between successive states.
\begin{align}
 & (P+1)L_t-(2P+1)H_t\notag\\[-2pt]
 &\qquad {}+2P(P+1)m_t \le F_{t+1}-F_t,\label{eq:localF}\\
 & 2L_t-3H_t+2(P+1)m_t\notag\\[-2pt]
 &\qquad {}-(P-1)e_t \le G_{t+1}-G_t.\label{eq:localG}
\end{align}
The functions $F,G$ are proof devices. The policy never evaluates them. At a boundary before releases a state records the source tokens, the capped time since the last wide release, all unfinished jobs with actual residual times and ages, the reservation flag and the recent nominal history. The available credit $z$ is retained separately. The history counts long narrow jobs released one slot earlier and, for $P=3$, two slots earlier. Together with the current arrivals it determines $h_t$. The state contains hidden information solely for checking the inequalities.

The complete tables in Online Resource~1 assign an interval of admissible $z$ to each of 37 states for $P=2$ and 120 states for $P=3$. For state $i$ the entries give
\begin{equation}\label{eq:potentials}
 F=F_i,\qquad G=G_i^0+\lambda_i\pos{z-c}.
\end{equation}
Only two rows for $P=3$ have nonzero slope. Both functions start at zero and are nonpositive at every empty state with a closed reservation.

For clarity, we describe the exhaustive check. For each row we enumerate $0\le k\le\lfloor x/P\rfloor$, every ordered string of $k$ new lengths in $\{1,P\}$, every allowed wide arrival and both choices when two narrow jobs wait. The possible changes of formula in the credit coordinate are separated by
\[
       0,\quad 1,\quad c-1,\quad c,\quad c+1.
\]
We check each point and each intervening open interval separately. These cuts resolve both $z\ge c$ and the correction in~\eqref{eq:potentials} after a credit increment. On each resulting region the update, the two differences and both left sides are affine in $(c,z)$. Substituting either endpoint for $z$ gives an affine function of $c$. It is nonnegative on $[c_*,\infty)$ if its value at $c_*$ and its slope are nonnegative. For strict tests on an open interval, at least one endpoint must have strictly positive value at $c_*$. This suffices by linear interpolation. The point cases use the actual dispatch rule, including equality.

Table~\ref{tab:cells} gives the counts for this subdivision. Each successor belongs to its stated row and credit interval, and substitution verifies~\eqref{eq:localF} and~\eqref{eq:localG}. The tables and transition rules appear in Online Resource~1. Online Resource~2 contains the exact arithmetic checker. In particular the verification covers all real $c\ge c_*$.

\begin{table}[htbp]
\centering
\caption{Certificate sizes. A transition cell fixes a state, releases, a selection and one region of available credit.}\label{tab:cells}
\begin{tabular}{@{}rrrrr@{}}
\toprule
$P$ & $c_*$ & States & Initial row & Transition cells\\
\midrule
2 & 6 & 37 & 35 & 1,010\\
3 & 4 & 120 & 0 & 2,335\\
\bottomrule
\end{tabular}
\end{table}

For example, consider the blocked arrival in Table~\ref{tab:example}. Before slot one the state is row 10 of the $P=2$ table. The next state is row 24. We have $L_t=3$, $R_t=2$, $h_t=m_t=1$ and $e_t=0$. The left sides are $9-15+12=6$ and $6-9+6=3$. The potential changes are $2-(-4)=6$ and $1-(-2)=3$. Both inequalities are tight. Summing them separately over the execution cancels the intermediate potentials and proves~\eqref{eq:first} and~\eqref{eq:second}.
\end{proof}

\subsection{Recovering the ratio}\label{sec:readout}

At this final boundary the reserve is closed and $K\le c+1$, so~\eqref{eq:stock} gives $\eff\le cM$. Lemma~\ref{lem:ledgers} now yields
\begin{align*}
 J&\le\frac{2P+1}{P+1}S-2PM,\\
 J&\le\frac32 S+
 \left(\frac{(P-1)c}{2}-(P+1)\right)M.
\end{align*}
The first bound decreases with $M$ while the second is nondecreasing by $c\ge c_*$. For nonempty input their intersection occurs at $M/S=1/((P+1)(c+2))$. The smaller bound is therefore at most the value at the intersection. Lemma~\ref{lem:offline} gives
\begin{equation}\label{eq:rho}
 J\le\left(1+\frac{Pc}{(P+1)(c+2)}\right)\OPT.
\end{equation}
The empty input has zero cost. With $\eta=1/(c+1)=\min\{\eps,\tau_P\}$ the factor in~\eqref{eq:rho} is $(2P+1+\eta)/((P+1)(1+\eta))$. At $\eta=\tau_P$ it equals $3/2$. This proves the claimed upper bound for positive allowances. Proposition~\ref{prop:safe} handles zero allowance.

\section{Matching lower bounds}\label{sec:lower}
Fix any deterministic algorithm satisfying~\eqref{eq:service} and the physical requirements. Suppose $J\le\beta\OPT+B_0$ for every finite admissible input. Then $\beta\ge1$ by considering arbitrarily many isolated jobs. We give two constructions. In each, a finite-prefix cost includes the full completion of all jobs released in that prefix. No episode resets the scheduler's memory.

\subsection{The cost of protecting wide arrivals}
Start with two long narrow jobs at time zero. Release another long narrow job at each positive multiple of $P$ and a wide job at $P-1,2P-1,\ldots$. The source can afford these releases exactly. Stop just after the first wide job that fails to start on release.

\begin{lemma}\label{lem:train}
If the first delay is at wide job $m\ge1$, the episode satisfies
\begin{align*}
 J&\ge(2P+1)m+1,\\
 \OPT&=(P+1)(m+1).
\end{align*}
\end{lemma}
\begin{proof}
Each of the first $m-1$ blocks of $P$ slots contains at most one narrow start. Otherwise both jobs would still be running in its last slot, blocking the wide release there. Number the $m+1$ narrow starts in chronological order as $s_0,\ldots,s_m$. Then $s_i\ge P\min\{i,m-1\}$. Subtracting the sum of narrow release times from the sum of these lower bounds gives
\[
 P\left(\sum_{i=0}^m\min\{i,m-1\}
       -\sum_{i=1}^{m-1} i\right)=P(m-1).
\]
Adding $P(m+1)$ units of processing gives at least $2Pm$ narrow flow time. Wide jobs contribute at least $m+1$.

The offline scheduler starts all narrow jobs at release, starts the first wide job at $P$ and all later wide jobs immediately. This costs $(P+1)(m+1)$. The first two narrow jobs and the first wide job require at least one unit of waiting in any schedule, so this cost is optimal.
\end{proof}

\begin{proposition}\label{prop:frac}
Every such algorithm satisfies
$\beta\ge(2P+1+\eps)/((P+1)(1+\eps))$.
\end{proposition}
\begin{proof}
It suffices to consider $\beta<(2P+1)/(P+1)$. After any completed finite history and a gap of $2P$ empty slots, the first delay in the construction must occur in finite time. Otherwise stop after $m$ immediate wide starts. The same block count gives cost at least $(2P+1)m$ for this episode. The offline schedule from Lemma~\ref{lem:train} remains feasible. With the past fixed, competitiveness would give
\[
 (2P+1)m\le\beta(P+1)(m+1)+C_{\rm past}
\]
for arbitrarily large $m$, a contradiction. Stopping future arrivals cannot change earlier decisions.

After the first delay in each episode, withhold new jobs until all current jobs complete, then leave $2P$ empty slots. This restores the token stock and wide spacing. Repeating indefinitely produces one admissible infinite input. Each episode ends in finite time because the algorithm must finish all jobs even if releases cease.

Let $T_n$ be the time after the $n$th gap, just before any further arrivals, and put $N_n=N(T_n)$. Let $J_n,\OPT_n$ be the costs of the input truncated there. The offline schedule of an episode of size $m$ finishes by $mP+1$, no later than the online completion of its delayed wide job. Thus the offline schedules concatenate. This gives the following bounds without assuming that the optimum is additive.
\begin{align*}
 M(T_n)&=n,\qquad N_n\ge n,\\
 J_n&\ge(2P+1)N_n+n,\\
 \OPT_n&\le(P+1)(N_n+n).
\end{align*}
The last release of an episode occurs before $mP$, and the remaining time until completion is bounded by the episode's total flow time. Counting the gaps gives
\begin{align*}
 T_n&\le PN_n+J_n+2Pn\\
    &\le [3P+2\beta(P+1)]N_n+B_0.
\end{align*}
This controls even deliberate idle time. Applying~\eqref{eq:service} on the single infinite input gives $n\le\eps N_n+o(T_n)$, hence $\limsup_n n/N_n\le\eps$. On the other hand,
\begin{align*}
 [2P+1-\beta(P+1)]N_n
 &\le[\beta(P+1)-1]n+B_0.
\end{align*}
The coefficient of $n$ is positive. Divide by $N_n$ and pass to the limit superior to obtain the bound.
\end{proof}

\subsection{The cost of hidden durations}

\begin{proposition}\label{prop:hidden}
Every such algorithm satisfies $\beta\ge3/2$.
\end{proposition}
\begin{proof}
At the start of an episode simulate two unit narrow jobs released together at local time zero with no future arrivals. If their starts differ, use this input. The cost is at least three, and the optimum is two.

If both would start at time $s$, release two long narrow jobs instead, followed by a wide job at $s+P-1$. Determinism permits the adversary to choose this branch before either job is released. Neither length can be observed before the common start, so both jobs start at $s$ and delay the wide job. The offline scheduler starts both narrow jobs at zero and the wide job at $\max\{P,s+P-1\}$, at cost at most $2P+2$.

Repeat on one infinite input using the same completion rule and $2P$ empty slots between episodes. The offline schedules fit inside their respective episodes. Let $d_n$ count long episodes among the first $n$. Then $M(T_n)=N(T_n)=d_n$ and $\OPT_n\le2n+2P d_n$. In both branches the duration of an episode is at most its flow time. In the long branch the two narrow jobs occupy the interval up to the wide arrival once started, and their flow includes the initial idle time $s$. Thus $T_n\le J_n+2Pn=O(n)$ by competitiveness.

Equation~\eqref{eq:service} gives $(1-\eps)d_n=o(T_n)$ and hence $d_n=o(n)$. The remaining episodes yield
\[
 3(n-d_n)\le J_n\le\beta(2n+2P d_n)+B_0.
\]
Division by $n$ proves the claim.
\end{proof}

\begin{proof}[Proof of Theorem~\ref{th:main}]
Propositions~\ref{prop:frac} and~\ref{prop:hidden} give the two lower bounds. The policies in Section~\ref{sec:policies} meet the service and completion requirements. Proposition~\ref{prop:safe} and~\eqref{eq:rho} give matching upper bounds without additive cost.
\end{proof}

\section{Discussion}\label{sec:discussion}

Raising $\eps$ from $1/7$ to $1/5$ leaves the optimal guarantee unchanged at $P=2$. At $P=3$ it lowers the ratio from $25/16$ to $3/2$. The extra slot matters because a wide arrival may then encounter two slots of remaining work on both narrow jobs.

Corollary~\ref{cor:widths} covers larger processor pools with the same feasible combinations of job classes. If two narrow jobs and a wide job fit together, the blocking examples used in the lower bounds no longer apply. Shorter gaps between wide releases could allow the same pair of narrow jobs to delay several wide arrivals. The bounds here are worst-case statements for the specified arrival envelope. Applying them to a particular cluster requires checking that envelope against its workload.

\subsection{Scope of verification}\label{sec:verification}

For the credit policy, the rational arithmetic checker verifies that the rank of a tagged narrow job increases by at least one whenever it remains queued across a transition. Since the rank is bounded, this confirms Lemma~\ref{lem:completion} for the credit policy.

For $P=2,3$, Lean~4 verifies optimality for $0<\eps<1/2$, the lower bounds at $\eps=0$ and the capacity equivalence in Corollary~\ref{cor:widths}.

At $\eps=0$, Lean verifies progress of a tagged job and proves immediate wide starts and the flow bound for finite labelled schedules obeying the dispatch rules. The construction of a causal policy generating these schedules remains analytic.

The author used OpenAI Codex to assist with drafting the English manuscript, developing the Python verification scripts and extending the Lean~4 formalization.

\section*{Statements and Declarations}
\phantomsection\addcontentsline{toc}{section}{Statements and Declarations}

\paragraph{Funding}
This research received no specific funding.

\paragraph{Competing interests}
The author declares no competing interests.

\paragraph{Author contributions}
Aleksandr E. Lyakh is the sole author and developed the model, algorithms and proofs.

\paragraph{Data and code availability}
The study uses no empirical workload data.

\noindent\textbf{Online Resource 1} (pp.~\pageref{supp:first}--\pageref{supp:last})\quad Complete state tables, credit domains, potentials and waiting ranks for $C_P(c)$ at $P=2,3$.

\noindent\textbf{Online Resource 2} (ancillary files)\quad Machine-readable tables, Python verification scripts and Lean~4 proofs with pinned dependencies.

\renewcommand{\bibfont}{\small}
\setlength{\bibsep}{.5em}

\phantomsection

\clearpage
\input{certificates}
\end{document}

%% file: certificates.tex
\newgeometry{margin=23mm,top=21mm,bottom=22mm}
\setlength{\parindent}{0pt}
\setlength{\parskip}{5pt}
\setcounter{page}{1}
\newcommand{\stitle}[2]{{\sffamily\small\color{ink}\bfseries ONLINE RESOURCE 1\hfill #1}\par
\vspace{2mm}{\color{ink}\hrule}\vspace{3mm}
{\sffamily\bfseries\LARGE #2}\par}
\newcommand{\sub}[1]{\par\smallskip{\sffamily\bfseries\large\color{ink}#1}\par\nobreak}
\renewcommand{\thepage}{S\arabic{page}}
\phantomsection\label{supp:first}
\addcontentsline{toc}{section}{Online Resource 1. Finite certificates for the credit policy}
\stitle{SUPPLEMENT}{Finite certificates for the credit policy}
{\large\bfseries Tight Competitive Ratios for Non-Clairvoyant Online Scheduling with Long-Term Service Constraints}\par
Aleksandr E. Lyakh \quad $\cdot$ \quad Novosibirsk State University, Russia\\
\href{mailto:a.lyakh@g.nsu.ru}{a.lyakh@g.nsu.ru}

\sub{What the tables establish}
The tables on pp.~S2--S5 specify every discrete state, its admissible credit interval, both potentials and the adjustment for the waiting rank. They certify the amortized bounds in Section~\ref{sec:balances} of the article. The credit policy itself uses none of the tables. The CSV files and two Python scripts in Online Resource~2 reproduce the check. The directory \texttt{lean} contains the separate Lean~4 development.

\sub{Reading a state}
Row $i$ describes a slot boundary after completions and before arrivals. The source has $x$ tokens. The elapsed time $b$ since the latest wide release is capped at $P$ and initially equals $P$. A waiting narrow job of true duration $p$ is denoted by $W_p$. A running job with $\rho$ slots remaining and age $a$ is denoted by $R_{\rho,a}$. The entry $D_w$ denotes a wide job that has waited $w$ slots. A dash means no job of that class is present. The reservation flag is $q$.

The history $\nu$ counts long narrow releases one slot ago for $P=2$. For $P=3$ it is the pair $(\nu_1,\nu_2)$ counting long releases one and two slots ago. These counts track nominal intervals independently of actual starts. Given $k$ new narrow jobs, a new wide job creates a conflict precisely when $k+\sum_j\nu_j=2$. The weight is one, except that it is two for $P=3$, $k=0$ and $\nu_1=2$. Without a new wide job the weight is zero.

\sub{Credit intervals and coefficients}
The column $d$ indexes the interval containing the available credit $z$. The strict upper bound for $P=2,d=3$ separates a state with a waiting job from a paid second start.
\begin{center}
\begin{tabular}{@{}lcccccc@{}}
\toprule
 & $d=0$ & $d=1$ & $d=2$ & $d=3$ & $d=4$ & $d=5$\\
\midrule
$P=2,\ c\ge6$ & $[0,c+1]$ & $[1,c+1]$ & $[0,1]$ & $[0,c)$ & --- & ---\\
$P=3,\ c\ge4$ & $[0,c+1]$ & $[1,c+1]$ & $[0,1]$ & $[c,c+1]$ & $[0,c]$ & $[1,c]$\\
\bottomrule
\end{tabular}
\end{center}
The remaining columns give $F_i$, $G_i^0$, $\lambda_i$, $\psi_0$ and $\psi_1$. With $e=\mathbf{1}_{\{z\ge c\}}$, the potentials and the waiting rank are
\[
  F=F_i,\qquad G=G_i^0+\lambda_i\max(0,z-c),\qquad
  \mathcal R=Pz+\psi_e .
\]
An old waiting job that remains queued must increase its rank by at least one per slot. The rank is bounded between $-1$ and $P(c+1)+2$ for fixed $c$. The check follows the same job identifier through each choice, even when two jobs have equal durations.
\newpage
\stitle{STATE TABLES \quad / \quad $P=2$}{State catalogue for $P=2$, rows 0--36}
For $c\ge6$ the initial state is row 35 with $z=c+1$. The last two columns both equal $-\mathbf{1}_{\{b=1\}}$. The potential $G$ is independent of $z$ in all 37 states.
\begin{center}
\small
\renewcommand{\arraystretch}{1.17}
\begin{tabular*}{\linewidth}{@{\extracolsep{\fill}}rrrlcccrrrrrr@{}}
\toprule
$i$ & $x$ & $b$ & Narrow jobs & Wide & $q$ & $\nu$ & $d$ & $F_i$ & $G_i^0$ & $\lambda_i$ & $\psi_0$ & $\psi_1$\\
\midrule
$0$ & $1$ & $1$ & $W_{1}$ & $\text{---}$ & $0$ & $0$ & $1$ & $-2$ & $0$ & $0$ & $-1$ & $-1$\\
$1$ & $1$ & $1$ & $R_{1,1},W_{1}$ & $\text{---}$ & $0$ & $1$ & $1$ & $-5$ & $-3$ & $0$ & $-1$ & $-1$\\
$2$ & $1$ & $1$ & $R_{1,1},W_{2}$ & $\text{---}$ & $0$ & $2$ & $1$ & $-5$ & $-3$ & $0$ & $-1$ & $-1$\\
$3$ & $1$ & $1$ & $R_{1,1}$ & $\text{---}$ & $0$ & $1$ & $1$ & $-5$ & $-2$ & $0$ & $-1$ & $-1$\\
$4$ & $1$ & $1$ & $W_{2}$ & $\text{---}$ & $0$ & $1$ & $1$ & $-2$ & $0$ & $0$ & $-1$ & $-1$\\
\addlinespace[3pt]
$5$ & $1$ & $1$ & $\text{---}$ & $\text{---}$ & $0$ & $0$ & $1$ & $-5$ & $-2$ & $0$ & $-1$ & $-1$\\
$6$ & $1$ & $2$ & $W_{1}$ & $\text{---}$ & $0$ & $0$ & $3$ & $1$ & $1$ & $0$ & $0$ & $0$\\
$7$ & $1$ & $2$ & $R_{1,1},W_{1}$ & $\text{---}$ & $0$ & $0$ & $3$ & $-4$ & $-2$ & $0$ & $0$ & $0$\\
$8$ & $1$ & $2$ & $R_{1,1},W_{1}$ & $\text{---}$ & $0$ & $1$ & $3$ & $1$ & $1$ & $0$ & $0$ & $0$\\
$9$ & $1$ & $2$ & $R_{1,1},R_{1,1}$ & $\text{---}$ & $1$ & $1$ & $2$ & $-9$ & $-5$ & $0$ & $0$ & $0$\\
\addlinespace[3pt]
$10$ & $1$ & $2$ & $R_{1,1},R_{1,1}$ & $\text{---}$ & $1$ & $2$ & $2$ & $-4$ & $-2$ & $0$ & $0$ & $0$\\
$11$ & $1$ & $2$ & $R_{1,1},W_{2}$ & $\text{---}$ & $0$ & $1$ & $3$ & $-4$ & $-2$ & $0$ & $0$ & $0$\\
$12$ & $1$ & $2$ & $R_{1,1},W_{2}$ & $\text{---}$ & $0$ & $2$ & $3$ & $1$ & $1$ & $0$ & $0$ & $0$\\
$13$ & $1$ & $2$ & $R_{1,1}$ & $\text{---}$ & $0$ & $1$ & $0$ & $-2$ & $-1$ & $0$ & $0$ & $0$\\
$14$ & $1$ & $2$ & $R_{1,1}$ & $\text{---}$ & $1$ & $0$ & $2$ & $-9$ & $-5$ & $0$ & $0$ & $0$\\
\addlinespace[3pt]
$15$ & $1$ & $2$ & $R_{1,1}$ & $\text{---}$ & $1$ & $1$ & $2$ & $-4$ & $-2$ & $0$ & $0$ & $0$\\
$16$ & $1$ & $2$ & $W_{2}$ & $\text{---}$ & $0$ & $1$ & $3$ & $1$ & $1$ & $0$ & $0$ & $0$\\
$17$ & $1$ & $2$ & $\text{---}$ & $\text{---}$ & $0$ & $0$ & $0$ & $-2$ & $-1$ & $0$ & $0$ & $0$\\
$18$ & $1$ & $2$ & $\text{---}$ & $\text{---}$ & $1$ & $0$ & $2$ & $-4$ & $-2$ & $0$ & $0$ & $0$\\
$19$ & $2$ & $1$ & $W_{1}$ & $\text{---}$ & $0$ & $0$ & $1$ & $0$ & $0$ & $0$ & $-1$ & $-1$\\
\addlinespace[3pt]
$20$ & $2$ & $1$ & $R_{1,1}$ & $\text{---}$ & $0$ & $0$ & $1$ & $-3$ & $-2$ & $0$ & $-1$ & $-1$\\
$21$ & $2$ & $1$ & $R_{1,1}$ & $\text{---}$ & $0$ & $1$ & $1$ & $-4$ & $-2$ & $0$ & $-1$ & $-1$\\
$22$ & $2$ & $1$ & $W_{2}$ & $\text{---}$ & $0$ & $0$ & $1$ & $-5$ & $-3$ & $0$ & $-1$ & $-1$\\
$23$ & $2$ & $1$ & $W_{2}$ & $\text{---}$ & $0$ & $1$ & $1$ & $-5$ & $-3$ & $0$ & $-1$ & $-1$\\
$24$ & $2$ & $1$ & $\text{---}$ & $D_{1}$ & $0$ & $0$ & $2$ & $2$ & $1$ & $0$ & $-1$ & $-1$\\
\addlinespace[3pt]
$25$ & $2$ & $1$ & $\text{---}$ & $\text{---}$ & $0$ & $0$ & $1$ & $-3$ & $-2$ & $0$ & $-1$ & $-1$\\
$26$ & $2$ & $2$ & $R_{1,1}$ & $\text{---}$ & $0$ & $0$ & $0$ & $-1$ & $0$ & $0$ & $0$ & $0$\\
$27$ & $2$ & $2$ & $R_{1,1}$ & $\text{---}$ & $0$ & $1$ & $0$ & $-2$ & $-1$ & $0$ & $0$ & $0$\\
$28$ & $2$ & $2$ & $\text{---}$ & $\text{---}$ & $0$ & $0$ & $0$ & $-1$ & $0$ & $0$ & $0$ & $0$\\
$29$ & $3$ & $1$ & $R_{1,1}$ & $\text{---}$ & $0$ & $1$ & $1$ & $-4$ & $-2$ & $0$ & $-1$ & $-1$\\
\addlinespace[3pt]
$30$ & $3$ & $1$ & $\text{---}$ & $\text{---}$ & $0$ & $0$ & $1$ & $-3$ & $-1$ & $0$ & $-1$ & $-1$\\
$31$ & $3$ & $2$ & $R_{1,1}$ & $\text{---}$ & $0$ & $0$ & $0$ & $-5$ & $-3$ & $0$ & $0$ & $0$\\
$32$ & $3$ & $2$ & $R_{1,1}$ & $\text{---}$ & $0$ & $1$ & $0$ & $-2$ & $-1$ & $0$ & $0$ & $0$\\
$33$ & $3$ & $2$ & $\text{---}$ & $\text{---}$ & $0$ & $0$ & $0$ & $0$ & $0$ & $0$ & $0$ & $0$\\
$34$ & $4$ & $1$ & $\text{---}$ & $\text{---}$ & $0$ & $0$ & $1$ & $-2$ & $-1$ & $0$ & $-1$ & $-1$\\
\addlinespace[3pt]
$35$ & $4$ & $2$ & $\text{---}$ & $\text{---}$ & $0$ & $0$ & $0$ & $0$ & $0$ & $0$ & $0$ & $0$\\
$36$ & $1$ & $2$ & $W_{2}$ & $\text{---}$ & $0$ & $0$ & $3$ & $1$ & $1$ & $0$ & $0$ & $0$\\
\bottomrule
\end{tabular*}
\end{center}
{\footnotesize $W_p$ waits, $R_{\rho,a}$ runs, $D_w$ has waited $w$ slots. Credit intervals $d$ are defined on p.~S1.}
\newpage
\stitle{STATE TABLES \quad / \quad $P=3$}{State catalogue for $P=3$, rows 0--39}
For $c\ge4$ the initial state is row 0 with $z=c+1$. The history pair is ordered from the most recent to the older release slot. Row 30 contributes $G=2-\max(0,z-c)$.
\begin{center}
\small
\renewcommand{\arraystretch}{1.17}
\begin{tabular*}{\linewidth}{@{\extracolsep{\fill}}rrrlcccrrrrrr@{}}
\toprule
$i$ & $x$ & $b$ & Narrow jobs & Wide & $q$ & $\nu$ & $d$ & $F_i$ & $G_i^0$ & $\lambda_i$ & $\psi_0$ & $\psi_1$\\
\midrule
$0$ & $6$ & $3$ & $\text{---}$ & $\text{---}$ & $0$ & $(0,0)$ & $0$ & $0$ & $0$ & $0$ & $0$ & $0$\\
$1$ & $6$ & $1$ & $\text{---}$ & $\text{---}$ & $0$ & $(0,0)$ & $1$ & $-3$ & $-1$ & $0$ & $0$ & $0$\\
$2$ & $4$ & $3$ & $\text{---}$ & $\text{---}$ & $0$ & $(0,0)$ & $0$ & $0$ & $0$ & $0$ & $0$ & $0$\\
$3$ & $4$ & $1$ & $\text{---}$ & $\text{---}$ & $0$ & $(0,0)$ & $1$ & $0$ & $0$ & $0$ & $0$ & $0$\\
$4$ & $4$ & $3$ & $R_{2,1}$ & $\text{---}$ & $0$ & $(1,0)$ & $0$ & $-3$ & $-1$ & $0$ & $0$ & $0$\\
\addlinespace[3pt]
$5$ & $4$ & $1$ & $R_{2,1}$ & $\text{---}$ & $0$ & $(1,0)$ & $1$ & $0$ & $0$ & $0$ & $0$ & $0$\\
$6$ & $1$ & $3$ & $\text{---}$ & $\text{---}$ & $1$ & $(0,0)$ & $2$ & $0$ & $0$ & $0$ & $0$ & $0$\\
$7$ & $1$ & $1$ & $W_{1}$ & $\text{---}$ & $0$ & $(0,0)$ & $1$ & $0$ & $0$ & $0$ & $0$ & $0$\\
$8$ & $1$ & $3$ & $R_{2,1}$ & $\text{---}$ & $1$ & $(1,0)$ & $2$ & $0$ & $0$ & $0$ & $0$ & $0$\\
$9$ & $1$ & $1$ & $W_{3}$ & $\text{---}$ & $0$ & $(1,0)$ & $1$ & $0$ & $0$ & $0$ & $0$ & $0$\\
\addlinespace[3pt]
$10$ & $1$ & $1$ & $R_{2,1},W_{1}$ & $\text{---}$ & $0$ & $(1,0)$ & $1$ & $0$ & $0$ & $0$ & $0$ & $0$\\
$11$ & $1$ & $3$ & $R_{2,1},R_{2,1}$ & $\text{---}$ & $1$ & $(2,0)$ & $2$ & $-6$ & $-2$ & $0$ & $0$ & $0$\\
$12$ & $1$ & $1$ & $R_{2,1},W_{3}$ & $\text{---}$ & $0$ & $(2,0)$ & $1$ & $0$ & $0$ & $0$ & $0$ & $0$\\
$13$ & $6$ & $2$ & $\text{---}$ & $\text{---}$ & $0$ & $(0,0)$ & $1$ & $0$ & $0$ & $0$ & $0$ & $0$\\
$14$ & $4$ & $2$ & $\text{---}$ & $\text{---}$ & $0$ & $(0,0)$ & $0$ & $0$ & $0$ & $0$ & $0$ & $0$\\
\addlinespace[3pt]
$15$ & $4$ & $2$ & $R_{2,1}$ & $\text{---}$ & $0$ & $(1,0)$ & $1$ & $-3$ & $-1$ & $0$ & $0$ & $0$\\
$16$ & $1$ & $2$ & $\text{---}$ & $\text{---}$ & $1$ & $(0,0)$ & $2$ & $0$ & $0$ & $0$ & $0$ & $0$\\
$17$ & $1$ & $2$ & $R_{2,1}$ & $\text{---}$ & $1$ & $(1,0)$ & $2$ & $0$ & $0$ & $0$ & $0$ & $0$\\
$18$ & $1$ & $2$ & $R_{2,1},R_{2,1}$ & $\text{---}$ & $1$ & $(2,0)$ & $2$ & $-6$ & $-2$ & $0$ & $0$ & $0$\\
$19$ & $5$ & $3$ & $\text{---}$ & $\text{---}$ & $0$ & $(0,0)$ & $0$ & $0$ & $0$ & $0$ & $0$ & $0$\\
\addlinespace[3pt]
$20$ & $5$ & $1$ & $\text{---}$ & $\text{---}$ & $0$ & $(0,0)$ & $1$ & $0$ & $0$ & $0$ & $0$ & $0$\\
$21$ & $2$ & $3$ & $\text{---}$ & $\text{---}$ & $0$ & $(0,0)$ & $0$ & $0$ & $0$ & $0$ & $0$ & $0$\\
$22$ & $2$ & $1$ & $\text{---}$ & $\text{---}$ & $0$ & $(0,0)$ & $1$ & $0$ & $0$ & $0$ & $0$ & $0$\\
$23$ & $2$ & $3$ & $R_{2,1}$ & $\text{---}$ & $0$ & $(1,0)$ & $0$ & $0$ & $0$ & $0$ & $0$ & $0$\\
$24$ & $2$ & $1$ & $R_{2,1}$ & $\text{---}$ & $0$ & $(1,0)$ & $1$ & $0$ & $0$ & $0$ & $0$ & $0$\\
\addlinespace[3pt]
$25$ & $5$ & $2$ & $\text{---}$ & $\text{---}$ & $0$ & $(0,0)$ & $1$ & $0$ & $0$ & $0$ & $0$ & $0$\\
$26$ & $2$ & $2$ & $\text{---}$ & $\text{---}$ & $0$ & $(0,0)$ & $1$ & $0$ & $0$ & $0$ & $0$ & $0$\\
$27$ & $2$ & $2$ & $R_{2,1}$ & $\text{---}$ & $0$ & $(1,0)$ & $1$ & $0$ & $0$ & $0$ & $0$ & $0$\\
$28$ & $5$ & $3$ & $R_{1,2}$ & $\text{---}$ & $0$ & $(0,1)$ & $0$ & $0$ & $0$ & $0$ & $0$ & $0$\\
$29$ & $5$ & $1$ & $R_{1,2}$ & $\text{---}$ & $0$ & $(0,1)$ & $1$ & $0$ & $0$ & $0$ & $0$ & $0$\\
\addlinespace[3pt]
$30$ & $2$ & $3$ & $R_{1,2},W_{1}$ & $\text{---}$ & $0$ & $(0,1)$ & $0$ & $4$ & $2$ & $-1$ & $2$ & $1$\\
$31$ & $2$ & $1$ & $R_{1,2},W_{1}$ & $\text{---}$ & $0$ & $(0,1)$ & $1$ & $1$ & $\tfrac{1}{3}$ & $0$ & $0$ & $0$\\
$32$ & $2$ & $3$ & $R_{1,2},W_{3}$ & $\text{---}$ & $0$ & $(1,1)$ & $0$ & $0$ & $0$ & $0$ & $0$ & $0$\\
$33$ & $2$ & $1$ & $R_{1,2},W_{3}$ & $\text{---}$ & $0$ & $(1,1)$ & $1$ & $0$ & $0$ & $0$ & $0$ & $0$\\
$34$ & $5$ & $2$ & $R_{1,2}$ & $\text{---}$ & $0$ & $(0,1)$ & $1$ & $0$ & $0$ & $0$ & $0$ & $0$\\
\addlinespace[3pt]
$35$ & $2$ & $2$ & $R_{1,2}$ & $\text{---}$ & $0$ & $(0,1)$ & $1$ & $0$ & $0$ & $0$ & $0$ & $0$\\
$36$ & $2$ & $2$ & $R_{1,2},R_{2,1}$ & $\text{---}$ & $0$ & $(1,1)$ & $1$ & $0$ & $0$ & $0$ & $0$ & $0$\\
$37$ & $2$ & $3$ & $R_{1,2}$ & $\text{---}$ & $0$ & $(0,1)$ & $0$ & $0$ & $0$ & $0$ & $0$ & $0$\\
$38$ & $2$ & $1$ & $R_{1,2}$ & $\text{---}$ & $0$ & $(0,1)$ & $1$ & $0$ & $0$ & $0$ & $0$ & $0$\\
$39$ & $2$ & $2$ & $R_{2,1}$ & $\text{---}$ & $0$ & $(0,1)$ & $1$ & $0$ & $0$ & $0$ & $0$ & $0$\\
\bottomrule
\end{tabular*}
\end{center}
{\footnotesize $W_p$ waits, $R_{\rho,a}$ runs, $D_w$ has waited $w$ slots. Credit intervals $d$ are defined on p.~S1.}
\newpage
\stitle{STATE TABLES \quad / \quad $P=3$}{State catalogue for $P=3$, rows 40--79}
Row 52 contributes $G=\max(0,z-c)$. Together with row 30 it accounts for both nonzero slopes in the three-slot model. Rows 41 and 59 illustrate different waiting ages for a delayed wide job.
\begin{center}
\small
\renewcommand{\arraystretch}{1.17}
\begin{tabular*}{\linewidth}{@{\extracolsep{\fill}}rrrlcccrrrrrr@{}}
\toprule
$i$ & $x$ & $b$ & Narrow jobs & Wide & $q$ & $\nu$ & $d$ & $F_i$ & $G_i^0$ & $\lambda_i$ & $\psi_0$ & $\psi_1$\\
\midrule
$40$ & $2$ & $3$ & $R_{1,2},R_{1,2}$ & $\text{---}$ & $1$ & $(0,2)$ & $2$ & $-12$ & $-4$ & $0$ & $0$ & $0$\\
$41$ & $2$ & $1$ & $R_{1,2},R_{1,2}$ & $D_{1}$ & $0$ & $(0,2)$ & $2$ & $2$ & $\tfrac{2}{3}$ & $0$ & $0$ & $0$\\
$42$ & $2$ & $2$ & $R_{1,2},R_{2,1}$ & $\text{---}$ & $0$ & $(0,2)$ & $1$ & $0$ & $0$ & $0$ & $0$ & $0$\\
$43$ & $3$ & $3$ & $\text{---}$ & $\text{---}$ & $0$ & $(0,0)$ & $0$ & $0$ & $0$ & $0$ & $0$ & $0$\\
$44$ & $3$ & $1$ & $\text{---}$ & $\text{---}$ & $0$ & $(0,0)$ & $1$ & $0$ & $0$ & $0$ & $0$ & $0$\\
\addlinespace[3pt]
$45$ & $3$ & $3$ & $R_{2,1}$ & $\text{---}$ & $0$ & $(1,0)$ & $0$ & $0$ & $0$ & $0$ & $0$ & $0$\\
$46$ & $3$ & $1$ & $R_{2,1}$ & $\text{---}$ & $0$ & $(1,0)$ & $1$ & $0$ & $0$ & $0$ & $0$ & $0$\\
$47$ & $3$ & $2$ & $\text{---}$ & $\text{---}$ & $0$ & $(0,0)$ & $1$ & $0$ & $0$ & $0$ & $0$ & $0$\\
$48$ & $3$ & $2$ & $R_{2,1}$ & $\text{---}$ & $0$ & $(1,0)$ & $1$ & $0$ & $0$ & $0$ & $0$ & $0$\\
$49$ & $3$ & $3$ & $R_{1,2}$ & $\text{---}$ & $0$ & $(0,1)$ & $0$ & $0$ & $0$ & $0$ & $0$ & $0$\\
\addlinespace[3pt]
$50$ & $3$ & $1$ & $R_{1,2}$ & $\text{---}$ & $0$ & $(0,1)$ & $1$ & $0$ & $0$ & $0$ & $0$ & $0$\\
$51$ & $3$ & $2$ & $R_{1,2}$ & $\text{---}$ & $0$ & $(0,1)$ & $1$ & $0$ & $0$ & $0$ & $0$ & $0$\\
$52$ & $3$ & $1$ & $W_{1}$ & $\text{---}$ & $0$ & $(0,0)$ & $1$ & $2$ & $0$ & $1$ & $0$ & $2$\\
$53$ & $3$ & $1$ & $W_{3}$ & $\text{---}$ & $0$ & $(1,0)$ & $1$ & $-9$ & $-3$ & $0$ & $0$ & $0$\\
$54$ & $3$ & $3$ & $R_{2,1}$ & $\text{---}$ & $0$ & $(0,1)$ & $0$ & $0$ & $0$ & $0$ & $0$ & $0$\\
\addlinespace[3pt]
$55$ & $3$ & $1$ & $W_{3}$ & $\text{---}$ & $0$ & $(0,1)$ & $1$ & $-9$ & $-3$ & $0$ & $0$ & $1$\\
$56$ & $3$ & $2$ & $R_{2,1}$ & $\text{---}$ & $0$ & $(0,1)$ & $1$ & $0$ & $0$ & $0$ & $0$ & $0$\\
$57$ & $3$ & $3$ & $R_{1,2}$ & $\text{---}$ & $0$ & $(0,0)$ & $0$ & $0$ & $0$ & $0$ & $0$ & $0$\\
$58$ & $3$ & $1$ & $\text{---}$ & $D_{1}$ & $0$ & $(0,0)$ & $2$ & $3$ & $1$ & $0$ & $0$ & $0$\\
$59$ & $3$ & $2$ & $\text{---}$ & $D_{2}$ & $0$ & $(0,0)$ & $2$ & $2$ & $\tfrac{2}{3}$ & $0$ & $0$ & $0$\\
\addlinespace[3pt]
$60$ & $1$ & $3$ & $\text{---}$ & $\text{---}$ & $0$ & $(0,0)$ & $0$ & $0$ & $0$ & $0$ & $0$ & $0$\\
$61$ & $1$ & $1$ & $\text{---}$ & $\text{---}$ & $0$ & $(0,0)$ & $1$ & $0$ & $0$ & $0$ & $0$ & $0$\\
$62$ & $1$ & $3$ & $R_{2,1}$ & $\text{---}$ & $0$ & $(1,0)$ & $0$ & $0$ & $0$ & $0$ & $0$ & $0$\\
$63$ & $1$ & $1$ & $R_{2,1}$ & $\text{---}$ & $0$ & $(1,0)$ & $1$ & $0$ & $0$ & $0$ & $0$ & $0$\\
$64$ & $1$ & $2$ & $\text{---}$ & $\text{---}$ & $0$ & $(0,0)$ & $0$ & $0$ & $0$ & $0$ & $0$ & $0$\\
\addlinespace[3pt]
$65$ & $1$ & $2$ & $R_{2,1}$ & $\text{---}$ & $0$ & $(1,0)$ & $0$ & $0$ & $0$ & $0$ & $0$ & $0$\\
$66$ & $4$ & $3$ & $R_{1,2}$ & $\text{---}$ & $0$ & $(0,1)$ & $0$ & $0$ & $0$ & $0$ & $0$ & $0$\\
$67$ & $4$ & $1$ & $R_{1,2}$ & $\text{---}$ & $0$ & $(0,1)$ & $1$ & $0$ & $0$ & $0$ & $0$ & $0$\\
$68$ & $1$ & $3$ & $R_{1,2},W_{1}$ & $\text{---}$ & $0$ & $(0,1)$ & $0$ & $3$ & $1$ & $0$ & $0$ & $0$\\
$69$ & $1$ & $1$ & $R_{1,2},W_{1}$ & $\text{---}$ & $0$ & $(0,1)$ & $1$ & $0$ & $0$ & $0$ & $0$ & $0$\\
\addlinespace[3pt]
$70$ & $1$ & $3$ & $R_{1,2},W_{3}$ & $\text{---}$ & $0$ & $(1,1)$ & $0$ & $3$ & $1$ & $0$ & $0$ & $0$\\
$71$ & $1$ & $1$ & $R_{1,2},W_{3}$ & $\text{---}$ & $0$ & $(1,1)$ & $1$ & $0$ & $0$ & $0$ & $0$ & $0$\\
$72$ & $4$ & $2$ & $R_{1,2}$ & $\text{---}$ & $0$ & $(0,1)$ & $1$ & $0$ & $0$ & $0$ & $0$ & $0$\\
$73$ & $1$ & $2$ & $R_{1,2}$ & $\text{---}$ & $0$ & $(0,1)$ & $1$ & $0$ & $0$ & $0$ & $0$ & $0$\\
$74$ & $1$ & $2$ & $R_{1,2},R_{2,1}$ & $\text{---}$ & $0$ & $(1,1)$ & $1$ & $0$ & $0$ & $0$ & $0$ & $0$\\
\addlinespace[3pt]
$75$ & $4$ & $2$ & $R_{2,1}$ & $\text{---}$ & $0$ & $(0,1)$ & $1$ & $-12$ & $-4$ & $0$ & $0$ & $0$\\
$76$ & $1$ & $2$ & $R_{2,1}$ & $\text{---}$ & $1$ & $(0,1)$ & $2$ & $0$ & $0$ & $0$ & $0$ & $0$\\
$77$ & $1$ & $2$ & $R_{2,1},R_{2,1}$ & $\text{---}$ & $1$ & $(1,1)$ & $2$ & $-15$ & $-5$ & $0$ & $0$ & $0$\\
$78$ & $4$ & $3$ & $R_{1,2}$ & $\text{---}$ & $0$ & $(0,0)$ & $0$ & $0$ & $0$ & $0$ & $0$ & $0$\\
$79$ & $4$ & $1$ & $R_{1,2}$ & $\text{---}$ & $0$ & $(0,0)$ & $1$ & $0$ & $0$ & $0$ & $0$ & $0$\\
\bottomrule
\end{tabular*}
\end{center}
{\footnotesize $W_p$ waits, $R_{\rho,a}$ runs, $D_w$ has waited $w$ slots. Credit intervals $d$ are defined on p.~S1.}
\newpage
\stitle{STATE TABLES \quad / \quad $P=3$}{State catalogue for $P=3$, rows 80--119}
All entries are exact. A zero coefficient is explicit, including in states used only to establish closure. The two rank corrections refer to $z<c$ and $z\ge c$, respectively.
\begin{center}
\small
\renewcommand{\arraystretch}{1.17}
\begin{tabular*}{\linewidth}{@{\extracolsep{\fill}}rrrlcccrrrrrr@{}}
\toprule
$i$ & $x$ & $b$ & Narrow jobs & Wide & $q$ & $\nu$ & $d$ & $F_i$ & $G_i^0$ & $\lambda_i$ & $\psi_0$ & $\psi_1$\\
\midrule
$80$ & $1$ & $3$ & $R_{1,2},W_{1}$ & $\text{---}$ & $0$ & $(0,0)$ & $0$ & $3$ & $1$ & $0$ & $0$ & $0$\\
$81$ & $1$ & $1$ & $R_{1,2},W_{1}$ & $\text{---}$ & $0$ & $(0,0)$ & $1$ & $0$ & $0$ & $0$ & $0$ & $0$\\
$82$ & $1$ & $3$ & $R_{1,2},W_{3}$ & $\text{---}$ & $0$ & $(1,0)$ & $0$ & $3$ & $1$ & $0$ & $0$ & $0$\\
$83$ & $1$ & $1$ & $R_{1,2},W_{3}$ & $\text{---}$ & $0$ & $(1,0)$ & $1$ & $0$ & $0$ & $0$ & $0$ & $0$\\
$84$ & $4$ & $2$ & $R_{2,1}$ & $\text{---}$ & $0$ & $(0,0)$ & $1$ & $-10$ & $-4$ & $0$ & $0$ & $0$\\
\addlinespace[3pt]
$85$ & $1$ & $2$ & $R_{2,1}$ & $\text{---}$ & $1$ & $(0,0)$ & $2$ & $0$ & $0$ & $0$ & $0$ & $0$\\
$86$ & $1$ & $2$ & $R_{2,1},R_{2,1}$ & $\text{---}$ & $1$ & $(1,0)$ & $2$ & $-13$ & $-5$ & $0$ & $0$ & $0$\\
$87$ & $2$ & $1$ & $W_{1}$ & $\text{---}$ & $0$ & $(0,0)$ & $1$ & $3$ & $1$ & $0$ & $0$ & $1$\\
$88$ & $2$ & $1$ & $W_{3}$ & $\text{---}$ & $0$ & $(1,0)$ & $1$ & $0$ & $0$ & $0$ & $0$ & $0$\\
$89$ & $2$ & $3$ & $R_{2,1}$ & $\text{---}$ & $0$ & $(0,1)$ & $0$ & $0$ & $0$ & $0$ & $0$ & $0$\\
\addlinespace[3pt]
$90$ & $2$ & $1$ & $W_{3}$ & $\text{---}$ & $0$ & $(0,1)$ & $1$ & $3$ & $1$ & $0$ & $0$ & $1$\\
$91$ & $5$ & $3$ & $R_{1,2}$ & $\text{---}$ & $0$ & $(0,0)$ & $1$ & $-9$ & $-3$ & $0$ & $0$ & $0$\\
$92$ & $2$ & $3$ & $R_{1,2},W_{1}$ & $\text{---}$ & $0$ & $(0,0)$ & $1$ & $3$ & $1$ & $0$ & $1$ & $1$\\
$93$ & $2$ & $3$ & $R_{1,2},W_{3}$ & $\text{---}$ & $0$ & $(1,0)$ & $1$ & $-9$ & $-3$ & $0$ & $0$ & $0$\\
$94$ & $2$ & $3$ & $R_{1,2}$ & $\text{---}$ & $0$ & $(0,0)$ & $3$ & $0$ & $0$ & $0$ & $0$ & $0$\\
\addlinespace[3pt]
$95$ & $2$ & $3$ & $R_{1,2},R_{1,2}$ & $\text{---}$ & $1$ & $(0,1)$ & $2$ & $-19$ & $-7$ & $0$ & $0$ & $0$\\
$96$ & $3$ & $1$ & $R_{1,2}$ & $\text{---}$ & $0$ & $(0,0)$ & $1$ & $0$ & $0$ & $0$ & $0$ & $0$\\
$97$ & $3$ & $2$ & $R_{2,1}$ & $\text{---}$ & $0$ & $(0,0)$ & $1$ & $0$ & $0$ & $0$ & $0$ & $0$\\
$98$ & $1$ & $3$ & $W_{1}$ & $\text{---}$ & $0$ & $(0,0)$ & $4$ & $3$ & $1$ & $0$ & $0$ & $0$\\
$99$ & $1$ & $3$ & $W_{3}$ & $\text{---}$ & $0$ & $(1,0)$ & $4$ & $3$ & $1$ & $0$ & $0$ & $0$\\
\addlinespace[3pt]
$100$ & $1$ & $3$ & $R_{2,1},W_{1}$ & $\text{---}$ & $0$ & $(1,0)$ & $4$ & $3$ & $1$ & $0$ & $0$ & $0$\\
$101$ & $1$ & $3$ & $R_{2,1},W_{3}$ & $\text{---}$ & $0$ & $(2,0)$ & $4$ & $1$ & $1$ & $0$ & $0$ & $0$\\
$102$ & $1$ & $2$ & $W_{1}$ & $\text{---}$ & $0$ & $(0,0)$ & $5$ & $3$ & $1$ & $0$ & $1$ & $0$\\
$103$ & $1$ & $2$ & $W_{3}$ & $\text{---}$ & $0$ & $(1,0)$ & $5$ & $3$ & $1$ & $0$ & $0$ & $0$\\
$104$ & $1$ & $2$ & $R_{2,1},W_{1}$ & $\text{---}$ & $0$ & $(1,0)$ & $5$ & $3$ & $1$ & $0$ & $1$ & $0$\\
\addlinespace[3pt]
$105$ & $1$ & $2$ & $R_{2,1},W_{3}$ & $\text{---}$ & $0$ & $(2,0)$ & $5$ & $0$ & $0$ & $0$ & $0$ & $0$\\
$106$ & $2$ & $1$ & $R_{2,1}$ & $\text{---}$ & $0$ & $(0,1)$ & $1$ & $0$ & $0$ & $0$ & $0$ & $0$\\
$107$ & $2$ & $3$ & $R_{1,2},W_{3}$ & $\text{---}$ & $0$ & $(0,2)$ & $4$ & $2$ & $2$ & $0$ & $1$ & $1$\\
$108$ & $2$ & $1$ & $R_{1,2},W_{3}$ & $\text{---}$ & $0$ & $(0,2)$ & $1$ & $0$ & $0$ & $0$ & $0$ & $0$\\
$109$ & $3$ & $2$ & $R_{1,2}$ & $\text{---}$ & $0$ & $(0,0)$ & $1$ & $0$ & $0$ & $0$ & $0$ & $0$\\
\addlinespace[3pt]
$110$ & $3$ & $3$ & $R_{2,1}$ & $\text{---}$ & $0$ & $(0,0)$ & $4$ & $0$ & $0$ & $0$ & $0$ & $0$\\
$111$ & $3$ & $1$ & $W_{3}$ & $\text{---}$ & $0$ & $(0,0)$ & $1$ & $-7$ & $-3$ & $0$ & $0$ & $0$\\
$112$ & $1$ & $2$ & $R_{2,1},W_{1}$ & $\text{---}$ & $0$ & $(0,1)$ & $5$ & $0$ & $0$ & $0$ & $0$ & $0$\\
$113$ & $1$ & $2$ & $W_{3}$ & $\text{---}$ & $0$ & $(0,1)$ & $5$ & $0$ & $0$ & $0$ & $1$ & $0$\\
$114$ & $1$ & $2$ & $R_{2,1},W_{3}$ & $\text{---}$ & $0$ & $(1,1)$ & $5$ & $-6$ & $-2$ & $0$ & $1$ & $0$\\
\addlinespace[3pt]
$115$ & $1$ & $2$ & $R_{2,1},W_{1}$ & $\text{---}$ & $0$ & $(0,0)$ & $5$ & $0$ & $0$ & $0$ & $0$ & $0$\\
$116$ & $1$ & $2$ & $W_{3}$ & $\text{---}$ & $0$ & $(0,0)$ & $5$ & $0$ & $0$ & $0$ & $1$ & $0$\\
$117$ & $1$ & $2$ & $R_{2,1},W_{3}$ & $\text{---}$ & $0$ & $(1,0)$ & $5$ & $-6$ & $-2$ & $0$ & $1$ & $0$\\
$118$ & $2$ & $3$ & $R_{2,1}$ & $\text{---}$ & $0$ & $(0,0)$ & $5$ & $0$ & $0$ & $0$ & $0$ & $0$\\
$119$ & $2$ & $3$ & $R_{1,2},W_{3}$ & $\text{---}$ & $0$ & $(0,1)$ & $5$ & $-5$ & $-1$ & $0$ & $2$ & $1$\\
\bottomrule
\end{tabular*}
\end{center}
{\footnotesize $W_p$ waits, $R_{\rho,a}$ runs, $D_w$ has waited $w$ slots. Credit intervals $d$ are defined on p.~S1.}
\newpage
\phantomsection\label{supp:last}
\stitle{VERIFICATION}{Reproducing the finite check}
\sub{One transition}
For each row, enumerate $k=0,\ldots,\lfloor x/P\rfloor$ and each ordered length string in $\{1,P\}^k$. Permit a new wide job only if $b=P$. Tag the previously waiting narrow job, if any, before appending arrivals. Use each possible first choice when two narrow jobs wait, including both orders of jobs with identical durations. Let $\bar b=0$ on a new wide arrival and $\bar b=b$ otherwise. Execute the credit policy in Fig.~\ref{fig:policy} of the paper with $g=\max(1,P-\bar b)$.

Advance one slot. Decrease the remaining processing time of each running job by one, increase its age by one and remove jobs whose remaining processing time is zero. A waiting narrow job retains its duration, and a waiting wide job gains one slot of waiting time. Update $x'=\min(2P,x-Pk+1)$ and $b'=\min(P,\bar b+1)$. If $\ell$ new narrow jobs have length $P$, set $\nu'=\ell$ for $P=2$ and $\nu'=(\ell,\nu_1)$ for $P=3$. Look up the resulting row and check its credit interval.

\sub{Checking each inequality for a continuum of parameters}
Write $L$ for the number of unfinished jobs, $R$ for the number running, $h$ for the conflict weight, $m$ for the indicator of a delayed new wide job and $e_t$ for the increment actually credited for an immediate start. With $K=z+cq$, verify
\begin{align*}
(P+1)L-(2P+1)(R+h)+2P(P+1)m &\le F'-F,\\
2L-3(R+h)+2(P+1)m-(P-1)e_t &\le G'-G,\\
K'-K &=e_t-cm.
\end{align*}
Check $\mathcal R'\ge\mathcal R+1$ only if the tagged job is still waiting. Check $F=G=0$ initially and $F,G\le0$ at every empty boundary with $q=0$. If $q=1$ after the last completion, advance one slot without arrivals to close the reservation.

The five points $0,1,c-1,c,c+1$ and the four open intervals between them give nine candidate regions. Keep only the regions inside the current row's domain. On a given region all comparisons must have a fixed truth value. For a required affine inequality $f(c,z)\ge0$, substitute each endpoint $z=\alpha c+\delta$. Both the value at $c_*$ and the slope in $c$ of the resulting function must be nonnegative. For strict positivity inside an open interval at least one endpoint value at $c_*$ must also be positive. The checker rejects an unresolved comparison. It uses integer and rational operations throughout.

\sub{Expected results}
Run \texttt{python check.py} from Online Resource~2 with Python 3.10 or later. No third-party libraries are required. The counts include separate choices and point regions. The last column is a subset of the preceding column.
\begin{center}
\begin{tabular}{@{}rrrr@{}}
\toprule
$P$ & States & Transition cells & Same job still waiting\\
\midrule
2 & 37 & 1,010 & 48\\
3 & 120 & 2,335 & 170\\
\bottomrule
\end{tabular}
\end{center}
Run \texttt{python compare\_lean.py} to compare the CSV data with the corresponding Lean source tables. This consistency check is independent of compiling the Lean proofs. Build instructions and the precise scope of formal verification appear in \texttt{lean/README.md}.